\documentclass[conference]{IEEEtran}
\IEEEoverridecommandlockouts

\usepackage{cite}
\usepackage{amsmath,amssymb,amsfonts}
\usepackage{graphicx}
\usepackage{textcomp}
\usepackage{xcolor}
\usepackage{booktabs}
\usepackage{array}
\usepackage{url}
\usepackage{multirow}
\usepackage{balance}
\usepackage{microtype}

\def\BibTeX{{\rm B\kern-.05em{\sc i\kern-.025em b}\kern-.08em
    T\kern-.1667em\lower.7ex\hbox{E}\kern-.125emX}}

\begin{document}

\title{Open-Data Malaria Risk Estimation Without Surveillance Data:\\
An End-to-End Pipeline and Validation Framework\\
for Data-Scarce Settings, Applied to Liberia}

\author{
  \IEEEauthorblockN{Timothy Belekollie}
  \IEEEauthorblockA{
    \textit{Carnegie Mellon University Africa}\\
    Kigali, Rwanda\\
    tbelekol@alumni.cmu.edu
  }
  \and
  \IEEEauthorblockN{Emmanuel J. Dorley}
  \IEEEauthorblockA{
    \textit{Department of Computer \& Information}\\
    \textit{Science \& Engineering, University of Florida}\\
    Gainesville, FL, USA\\
    edorley@ufl.edu
  }
}

\maketitle

\begin{abstract}
A fundamental obstacle to malaria early warning in sub-Saharan
Africa is the near-total absence of subnational ground-truth
surveillance data in many high-burden countries.
Liberia exemplifies this problem: despite an estimated malaria
incidence of 181.8 cases per 1{,}000 population at risk in 2022,
no published ML-based county-level prediction system exists for
the country, and no monthly county incidence data is publicly
available.
This paper asks a precise methodological question: \textit{can
an end-to-end open-data pipeline be assembled for a country with
no surveillance, and what can and cannot be validated without
ground truth?}

We build the first publicly documented ML pipeline for
county-level malaria risk estimation in Liberia, integrating
satellite rainfall (CHIRPS~v2.0), temperature and humidity
(Open-Meteo), and WHO national incidence disaggregated to
1{,}440 county-months (2016--2023).
We construct the target two ways: with census population
weights, the default choice when no subnational data exist, and
with county parasite prevalence from the 2009 and 2011 Malaria
Indicator Surveys (MIS).
We then validate both against \emph{held-out} county
prevalence from the 2016 and 2022 MIS, computed from
geolocated rapid diagnostic test results.
Both XGBoost models score almost identically on internal
metrics (AUROC 0.994 and 0.982), yet the census-weighted model's
county rankings are uncorrelated with observed prevalence
(Spearman $r_s = 0.19$ vs.\ MIS~2016; $-0.37$ vs.\ MIS~2022),
ranking urban Montserrado, the lowest-prevalence county,
fourth-highest.
The survey-anchored model recovers spatial validity
($r_s = 0.73$, $p = 0.002$ vs.\ MIS~2016; $0.49$, $p = 0.062$
vs.\ MIS~2022), almost all of which comes from the survey anchor
itself ($r_s = 0.75$ without any model). A seasonal na\"ive
baseline also reaches AUROC 1.0, showing that outbreak
classification on a constructed target measures seasonality,
not skill.
Our central finding is therefore a warning: in surveillance-poor
settings, internal performance metrics cannot detect spatial
invalidity, and two historical household surveys contribute more
spatial validity than the climate model does.
We release the pipeline as a template that requires no
proprietary data or GPU, and we state explicitly what it cannot
validate: the timing of county-level outbreaks.
\end{abstract}


\section{Introduction}

Malaria is among the most consequential infectious diseases in
sub-Saharan Africa, responsible for an estimated 249 million cases
and 608{,}000 deaths globally in 2022, with the African region
accounting for approximately 94\% of all cases~\cite{who2023}.
Within West Africa, Liberia carries a disproportionate burden:
the WHO estimates national malaria incidence at 181.8 cases per
1{,}000 population at risk in 2022---a figure that, while
reflecting an improving trend from a peak of 423.2 in 2003,
places Liberia among the highest-burden nations globally.
Malaria remains a leading cause of outpatient consultation
and under-five mortality in Liberia~\cite{liberia_msp2021}.
The burden is not uniform: averaged over the 2016 and 2022
Malaria Indicator Surveys, county parasite prevalence ranged
from roughly 12\% in urban Montserrado to 61\% in Grand Kru,
with the highest burden in the south-east
(Grand Kru, River Gee, Maryland)~\cite{mis2016,mis2022}.

Effective malaria control requires not only treatment and
prevention but also \emph{anticipation}: knowing where and when
outbreak risk is elevated allows health systems to pre-position
artemisinin-based combination therapies, deploy indoor residual
spraying campaigns, and mobilize community health workers in
advance of transmission peaks.
This early warning imperative is especially critical in Liberia,
where health system capacity is unevenly distributed across
counties, where logistical lead times for commodity resupply
can exceed six weeks, and where the 2014--2016 Ebola crisis
severely disrupted routine malaria surveillance infrastructure
that has only partially recovered~\cite{liberia_msp2021}.
Yet early warning in practice requires predictions at the
\emph{county} level---where Liberia's 15 administrative units
each manage their own health resource allocation under the
National Health Information System---not the national level where
WHO aggregate statistics are published.

Machine learning has emerged as a promising approach for
climate-driven disease forecasting.
\textit{Plasmodium falciparum}---the dominant malaria parasite
in Liberia---requires \textit{Anopheles gambiae} mosquitoes as
a vector, and mosquito breeding, survival, and biting rates are
strongly modulated by environmental conditions~\cite{smith2014}.
Rainfall creates standing water for larval development,
temperature governs the parasite's extrinsic incubation period
(below 18$^\circ$C and above 32$^\circ$C development stalls),
and humidity affects adult mosquito survival---all creating
predictable lagged relationships between climate signals and
observed case counts that ML models can exploit.
Crucially, this climate--disease linkage means that satellite-derived
climate data, which is available globally and freely,
can serve as a proxy for the ground-based surveillance data
that Liberia's health information system cannot reliably provide.

Despite significant advances in ML-based malaria prediction
across Africa, Liberia has received virtually no attention in
this literature.
Most published models focus on East Africa---Kenya, Ethiopia,
Uganda, Tanzania---where routine health information systems
provide denser ground-truth data~\cite{semakula2020,sesay2023,
fuller2025arima}.
West Africa, and Liberia in particular, is absent from the ML
malaria forecasting literature.
Moreover, almost no published model explicitly audits what can
and cannot be validated in the absence of ground-truth
surveillance data---a critical gap for researchers working in
countries where that data does not exist.

This paper asks a precise question: \textit{can an end-to-end
open-data pipeline be assembled for county-level malaria risk
estimation in a country with no surveillance, and what can
and cannot be validated without ground truth?}
We answer this for Liberia, and in doing so provide a
reproducible methodological template for other West African
countries in the same position.

This paper makes the following contributions:
\begin{enumerate}
  \item We \textbf{assemble an end-to-end county-level pipeline}
        for a country with no public subnational surveillance
        data, using only free satellite, climate, census, and WHO
        data, and make it fully reproducible without GPU or
        institutional agreements.
  \item We \textbf{validate county risk rankings against held-out
        household survey data}: county \textit{P.~falciparum}
        prevalence from the 2016 and 2022 Liberia MIS, computed
        from geolocated rapid diagnostic test results.
  \item We \textbf{show that internal metrics are blind to spatial
        invalidity}: census- and survey-anchored targets give
        near-identical AUROC (0.994 vs.\ 0.982) but opposite spatial
        validity ($r_s = 0.19$ vs.\ $0.73$). Population-weighted
        disaggregation, the default in the absence of data, ranks
        the capital-city county as high-burden when it is the
        lowest-prevalence county in Liberia.
  \item We \textbf{quantify how much spatial validity the model
        adds}: almost none beyond the 2009--2011 survey anchor
        ($r_s = 0.73$ vs.\ $0.75$), which tells researchers where
        to invest effort: in subnational anchors, not model
        complexity.
  \item We provide a \textbf{transferable template and validation
        protocol} for other countries with DHS/MIS surveys but no
        public HMIS data.
\end{enumerate}

\section{Related Work}

\subsection{ML-Based Malaria Prediction in Africa}

Machine learning has been increasingly applied to malaria
forecasting across sub-Saharan Africa.
Semakula et al.~\cite{semakula2020} applied Bayesian
spatio-temporal models to sub-national malaria risk estimation
in Rwanda, demonstrating that spatially structured models
substantially outperform non-spatial approaches and that routine
health facility data can support county-level malaria risk
stratification even in data-scarce settings.
Sesay et al.~\cite{sesay2023} conducted a systematic review of
machine learning--based malaria modeling studies, reporting that
tree-based ensemble methods such as Random Forest and
gradient-boosted trees are among the most frequently used and
high-performing approaches across diverse settings and data
conditions.
Complementary empirical work in African and other endemic
settings has compared classical time-series models with machine
learning approaches for malaria incidence forecasting.
Studies combining ARIMA-type models with tree-based ensembles
or hybrid ARIMA--ML frameworks generally find that flexible,
non-linear models improve predictive accuracy over purely linear
time-series baselines, especially when incorporating climatic
and environmental covariates~\cite{hussain2025hybrid,
fuller2025arima,wang2019malaria}.
Notably, none of these studies address Liberia or West Africa
more broadly, and none provide county-level predictions with
SHAP-based interpretability or explicit lead-time analysis.

\subsection{Climate Features for Vector-Borne Disease}

The relationship between climate and malaria transmission is
well established in the epidemiological literature.
Rainfall creates breeding sites for \textit{Anopheles} larvae,
with peak transmission typically occurring four to six weeks
after heavy rainfall---reflecting the combined duration of
larval development ($\approx$2 weeks), the gonotrophic cycle,
and the \textit{Plasmodium} extrinsic incubation
period~\cite{smith2014}.
CHIRPS v2.0~\cite{funk2015} is a satellite-gauge merged rainfall
product at 0.05$^\circ$ spatial resolution providing monthly
precipitation estimates across Africa from 1981 to the present.
Independent validation studies confirm that CHIRPS achieves
strong performance for rainfall estimation across West
Africa~\cite{houngnibo2023}, making it the appropriate source
for our county-level rainfall features.
Temperature governs the parasite's extrinsic incubation period,
creating a nonlinear relationship between thermal conditions and
transmission efficiency that motivates including both raw
temperature and anomaly features in our model.

\subsection{Interpretable ML for Health Applications in
Low-Resource Settings}

Growing demand for model interpretability in public health
settings has elevated the importance of SHAP (SHapley Additive
exPlanations)~\cite{lundberg2020}, which provides theoretically
grounded per-prediction feature attributions based on cooperative
game theory.
In the malaria context, SHAP analysis can verify that predictions
are driven by biologically meaningful climate signals rather than
spurious correlations---a crucial validation step when
ground-truth data is limited and direct experimental validation
is not feasible.
Several recent papers have emphasized that interpretability in
low-resource health AI settings is not merely a scientific
nicety but a prerequisite for deployment trust: public health
officials who cannot understand why a model issues a warning are
unlikely to act on it~\cite{hussain2025hybrid,sesay2023}.

\subsection{Tabular ML vs.\ Deep Learning Under Data Scarcity}

A growing body of empirical work has established that gradient
boosted trees outperform deep learning on tabular datasets,
particularly under limited data~\cite{grinsztajn2022}.
This finding has important implications for low-resource African
health settings, where monthly county-level surveillance data is
typically sparse.
Our setting---840 training observations from 15 counties and
60 months---falls squarely in the regime where XGBoost is
expected to outperform sequence models such as LSTM,
and our results confirm this expectation.

\section{Study Area and Data}

\subsection{Study Area}

Liberia is a West African nation of approximately 5.25 million
people (2022 census)~\cite{lisgis2023}, divided into 15 counties
ranging in population from 90{,}819 (Rivercess) to 1{,}920{,}965
(Montserrado).
Liberia's climate is tropical, with a bimodal rainy season peaking
in May--June and September--October.
Mean annual rainfall ranges from approximately 1{,}800~mm in
interior counties to over 4{,}000~mm along the northwestern
coast, creating significant cross-county variation in the climate
signals that drive malaria transmission.
Elevation varies from near sea level in coastal counties to over
400~m in Nimba county, with higher elevation associated with
cooler temperatures that slow the \textit{Plasmodium} extrinsic
incubation period and reduce transmission intensity.
Malaria is hyperendemic throughout Liberia, with
\textit{Plasmodium falciparum} accounting for over 95\% of
confirmed cases and transmission occurring year-round but
peaking approximately four to eight weeks after rainy season
onset.
Household surveys show substantial county-level variation:
mean 2016--2022 MIS parasite prevalence ranges from 11.9\% in
Montserrado to 60.6\% in Grand Kru, a five-fold difference
that motivates county-level rather than national modelling.

\subsection{Disease Outcome Data and Disaggregation}

National annual malaria incidence estimates for Liberia were
obtained from the WHO Global Health Observatory (GHO) API,
indicator \texttt{MALARIA\_INCIDENCE\_PER\_1000\_POPULATION\_AT\_RISK},
covering 2000--2024~\cite{who2023}.
Because ground-truth monthly county-level incidence data is not
publicly available for Liberia---a structural gap in the country's
health information system that we explicitly identify as a
limitation---we disaggregate national annual figures to the
county-month level using a two-stage spatial-temporal model.

\noindent\textbf{Stage 1---Spatial disaggregation.}
For county $c$ with rural fraction $\rho_c$ and population $P_c$
(from the 2022 LISGIS census~\cite{lisgis2023} and DHS
2019--20~\cite{dhs2021}), the county spatial weight is:
\begin{equation}
  w_c^{(\mathrm{sp})} =
    \frac{\rho_c P_c}{\sum_{c'=1}^{15} \rho_{c'} P_{c'}}
  \label{eq:spatial_weight}
\end{equation}
Rural-weighted population is used because rural populations
face substantially higher malaria transmission risk than urban
populations due to differences in housing quality, access to
prevention measures, and proximity to breeding habitats.

\noindent\textbf{Stage 2---Temporal disaggregation.}
Monthly weights are derived from county CHIRPS seasonal rainfall
profiles with a one-month lag:
\begin{equation}
  w_{c,m}^{(\mathrm{seas})} =
    \frac{\bar{r}_{c,m+1}}{\sum_{m'=1}^{12} \bar{r}_{c,m'}}
  \label{eq:temporal_weight}
\end{equation}
where $\bar{r}_{c,m}$ is the mean CHIRPS rainfall for county $c$
in calendar month $m$ over 2016--2023.
The one-month shift approximates the lag between rainfall and
peak case presentation~\cite{smith2014}.
The final estimated county-month incidence rate for year $y$,
county $c$, and month $m$ is:
\begin{equation}
  \hat{\lambda}_{c,m,y} =
    \Lambda_y \times 12 \times w_{c,m}^{(\mathrm{seas})} \times
    \frac{w_c^{(\mathrm{sp})}}{\bar{w}^{(\mathrm{sp})}}
  \label{eq:disagg}
\end{equation}
where $\Lambda_y$ is the WHO national annual incidence for year
$y$, the factor 12 converts from annual to monthly scale, and
$\bar{w}^{(\mathrm{sp})} = 1/15$.
Estimated incidence is capped at 800 cases per 1{,}000 to
prevent extreme outliers in low-population counties.
We refer to this target as \textbf{census-weighted}.

\noindent\textbf{Survey-anchored alternative.}
Because census weights encode population, not transmission, we
also construct a \textbf{MIS-anchored} target that replaces the
spatial weight with county parasite prevalence from the two
\emph{earliest} MIS rounds (Section~\ref{sec:mis}):
\begin{equation}
  w_c^{(\mathrm{MIS})} =
    \frac{\pi_c}{\tfrac{1}{15}\sum_{c'} \pi_{c'}},\qquad
  \pi_c = \tfrac{1}{2}\left(\pi_c^{2009} + \pi_c^{2011}\right)
  \label{eq:mis_weight}
\end{equation}
where $\pi_c^{y}$ is the survey-weighted PfPR of county $c$ in
MIS round $y$. Eq.~\eqref{eq:disagg} is then applied with
$w_c^{(\mathrm{MIS})}$ in place of
$w_c^{(\mathrm{sp})}/\bar{w}^{(\mathrm{sp})}$.
The 2016 and 2022 rounds are never used in target construction,
features, or tuning, and are reserved for validation.

\subsection{Malaria Indicator Survey Data}
\label{sec:mis}

We obtained the Household Member (PR) recode files for the
Liberia MIS 2009, 2011, 2016, and 2022 from the DHS
Program~\cite{mis2009,mis2011,mis2016,mis2022}.
Each round tests children aged 6--59 months for
\textit{P.~falciparum} by rapid diagnostic test (RDT;
variable \texttt{hml35}).
County PfPR is the survey-weighted positive fraction
(weight \texttt{hv005}$/10^6$).
Because the survey region variable (\texttt{hv024}) identifies
only six regions, we assign each household to a county either
by the survey's county variable, where present, or by joining
survey cluster GPS coordinates to GADM county polygons.
DHS displaces cluster coordinates by up to 2~km (urban) and
5~km (rural; 1\% up to 10~km), so a small number of
clusters near county borders may be misassigned; we treat this
as noise in the validation.
To verify our processing, we recomputed survey-weighted RDT
prevalence for the six official survey regions and compared it
with the values published by the DHS Program for all four rounds
(24 region-years)~\cite{dhs_statcompiler}. Our estimates differ
from the official values by a mean of 0.17 percentage points
(maximum 0.5), and all 24 fall within the published 95\%
confidence intervals.
County sample sizes range from 90 to 673 tested children per
round (smallest: Gbapolu 2011, $n=90$; Grand Gedeh 2016,
$n=91$; River Gee 2016, $n=112$).

\subsection{Climate and Environmental Features}

Table~\ref{tab:data} summarises all data sources.
Monthly county-level rainfall was obtained from CHIRPS
v2.0~\cite{funk2015} monthly Africa-wide GeoTIFF files for
2016--2023 and aggregated to county polygons using population-weighted
zonal statistics via Python's \texttt{rasterstats}
library.
County boundaries were sourced from GADM v4.1~\cite{hijmans2023}.

Temperature and relative humidity were obtained from the
Open-Meteo Historical Weather API~\cite{zippenfenig2023} at
daily temporal resolution for each county centroid and
aggregated to monthly means.
Relative humidity was derived from 2~m temperature $T$ and
dewpoint temperature $T_d$ via the Magnus formula:
\begin{equation}
  \mathrm{RH} = 100 \times
    \frac{\exp\!\left(\frac{17.625\,T_d}{243.04+T_d}\right)}
         {\exp\!\left(\frac{17.625\,T}{243.04+T}\right)}
  \label{eq:magnus}
\end{equation}

A \textbf{rainfall-derived vegetation proxy} (RVP) was computed
from CHIRPS monthly rainfall using the log-linear relationship
established for tropical Africa~\cite{anyamba2012}:
\begin{equation}
  \mathrm{RVP}_{c,m} =
    0.30 + 0.095 \ln(r_{c,m} + 1),
  \quad \text{clipped to } [0.25, 0.80]
  \label{eq:rvp}
\end{equation}
This variable proxies surface moisture and habitat suitability
conditions associated with mosquito breeding.
Because RVP is a direct transformation of rainfall rather than
an independently observed vegetation index, it is collinear with
other rainfall features; its marginal contribution is tested in
the ablation study (Table~\ref{tab:ablation}).
Direct satellite NDVI retrieval was precluded by cloud
contamination and URL signing expiry issues; this is
documented as a limitation.

\begin{table}[t]
  \caption{Data Sources Summary}
  \label{tab:data}
  \centering
  \small
  \setlength{\tabcolsep}{4pt}
  \begin{tabular}{lllll}
    \toprule
    \textbf{Variable} & \textbf{Source} & \textbf{Res.}
      & \textbf{Period} & \textbf{Access}\\
    \midrule
    Malaria incidence & WHO GHO~\cite{who2023}
      & Nat./annual & 2000--24 & Free API\\
    Rainfall & CHIRPS v2.0~\cite{funk2015}
      & 0.05$^\circ$/mo & 2016--23 & Free DL\\
    Temperature & Open-Meteo~\cite{zippenfenig2023}
      & County/mo & 2016--23 & Free API\\
    Humidity & Open-Meteo~\cite{zippenfenig2023}
      & County/mo & 2016--23 & Derived\\
    RVP (veg.\ proxy) & Derived~\cite{anyamba2012}
      & County/mo & 2016--23 & Derived\\
    Admin bounds & GADM v4.1~\cite{hijmans2023}
      & County & Static & Free DL\\
    Population & LISGIS~\cite{lisgis2023}
      & County & 2022 & Public\\
    Rural fraction & DHS~\cite{dhs2021}
      & County & 2019--20 & Free\\
    \bottomrule
  \end{tabular}
\end{table}

\subsection{Final Dataset Summary}

The final merged panel contains 1{,}440 observations
(15 counties $\times$ 96 months) with zero missing values
across all columns.
Table~\ref{tab:summary_stats} reports summary statistics
for the four raw climate variables and the target.

\begin{table}[t]
  \caption{Summary Statistics of Raw Features (n=1,440)}
  \label{tab:summary_stats}
  \centering
  \small
  \setlength{\tabcolsep}{4pt}
  \begin{tabular}{lrrrr}
    \toprule
    \textbf{Variable} & \textbf{Min} & \textbf{Mean}
      & \textbf{Max} & \textbf{Std}\\
    \midrule
    Rainfall (mm/mo)          &  6.7 & 218.5 & 780.1 & 155.1\\
    Temperature ($^\circ$C)   & 22.4 &  25.0 &  27.9 &   1.0\\
    Humidity (\%)             & 38.0 &  85.9 &  94.7 &   6.8\\
    RVP (veg.\ proxy)         & 0.49 &  0.75 &  0.80 &  0.07\\
    Incidence, census (/1k)   &  5.6 & 257.9 & 800.0 & 224.1\\
    Incidence, MIS-anch.\ (/1k)&  8.0 & 272.3 & 800.0 & 196.6\\
    \bottomrule
  \end{tabular}
\end{table}

\section{Methodology}

\begin{figure*}[t]
  \centering
  \includegraphics[width=\textwidth]{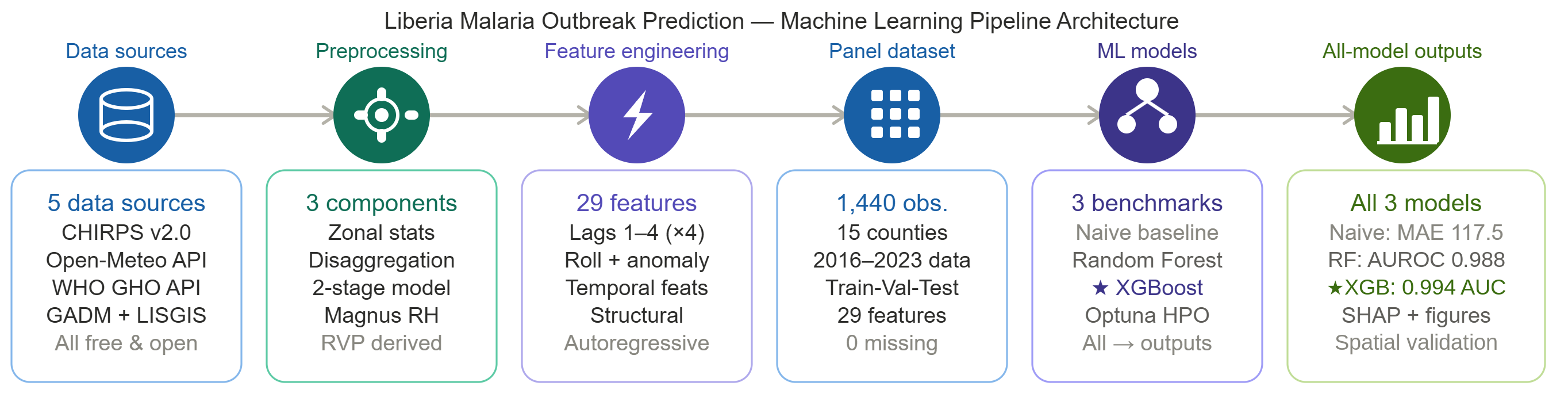}
  \caption{End-to-end machine learning pipeline for county-level
    malaria outbreak prediction in Liberia. The pipeline integrates
    five open data sources, applies a two-stage disease
    disaggregation model, engineers 29 predictive features, and
    benchmarks three models on a temporally split panel of
    1{,}440 county-month observations. All three models are
    evaluated and their metrics reported in the outputs stage.}
  \label{fig:architecture}
\end{figure*}

Fig.~\ref{fig:architecture} provides an overview of the
end-to-end pipeline, from open data sources through feature
engineering, model training, and SHAP interpretability to
research outputs.

\subsection{Feature Engineering}

We engineer 29 predictive features from four raw climate
variables.
All features are computed within county groups to prevent
cross-county information leakage, and all feature statistics
are estimated from the training set only.

\noindent\textbf{Lag features (16).}
For each climate variable $v \in \{\text{rainfall},
\text{temperature}, \text{RVP}, \text{humidity}\}$ and
county $c$:
\begin{equation}
  v_{c,t}^{(\ell)} = v_{c,t-\ell}, \quad \ell \in \{1,2,3,4\}
  \label{eq:lag}
\end{equation}
Lags of one to four months span the delay between rainfall and
case presentation: the combined duration of the \textit{Anopheles} larval
development period ($\approx$2 weeks), gonotrophic cycle, and
\textit{Plasmodium} extrinsic incubation period yields a
four-to-six-week total lag from rainfall event to case
presentation~\cite{smith2014}.

\noindent\textbf{Rolling and cumulative statistics (5).}
Three-month rolling means capture sustained climate conditions;
a four-month cumulative rainfall captures prolonged wet season
effects; and a three-month rainfall standard deviation captures
volatility:
\begin{equation}
  \bar{v}_{c,t}^{(3)} = \tfrac{1}{3}
    \textstyle\sum_{\ell=1}^{3} v_{c,t-\ell}, \quad
  R_{c,t}^{(\mathrm{cum})} = \textstyle\sum_{\ell=1}^{4} r_{c,t-\ell}
  \label{eq:rolling}
\end{equation}

\noindent\textbf{Anomaly features (4).}
Deviations from the seasonal mean capture whether conditions
were unusually wet or hot. To avoid leakage, the anomaly uses
the \emph{lagged} value:
\begin{equation}
  a_{v,c,t} = v_{c,t-1} - \mu_{v,c,m(t-1)}
  \label{eq:anomaly}
\end{equation}
where $\mu_{v,c,m}$ is the training-period (2016--2020) mean of
variable $v$ for county $c$ in calendar month $m$.

\noindent\textbf{Temporal features (4).}
Month is encoded cyclically as $\sin(2\pi m/12)$ and
$\cos(2\pi m/12)$, alongside a binary rainy season indicator
($m \in \{5,\ldots,10\}$) and a normalized year index
$\tilde{t} = (t_{\mathrm{year}} - 2016)/7$ to capture secular
trends in net coverage of prevention interventions.

\noindent\textbf{Structural features (2).}
County elevation (metres, from GADM/SRTM) and rural fraction
(from DHS 2019--20) are included as static covariates.
These capture persistent cross-county heterogeneity in
baseline transmission risk that cannot be inferred from
time-varying climate signals alone.

\noindent\textbf{Autoregressive features (2).}
Lagged target values $y_{c,t-1}$ and $y_{c,t-2}$ capture
temporal persistence in disease burden, reflecting the strong
autocorrelation structure of malaria incidence time series.

\subsection{Temporal Train/Validation/Test Split}

We apply a strict temporal split to prevent data leakage:
\textbf{Training:} Jan 2016--Dec 2020 ($n=840$);
\textbf{Validation:} Jan 2021--Dec 2021 ($n=180$, for
hyperparameter tuning only);
\textbf{Test:} Jan 2022--Dec 2023 ($n=360$, held out until
final evaluation).
All feature statistics are estimated from the training set only.
Random splits are explicitly avoided, as they would allow future
climate information to leak into the training set via lagged
features.

\subsection{Models}

\noindent\textbf{Seasonal Na\"ive Baseline.}
The seasonal na\"ive predictor assigns each test observation
the historical mean incidence for the same county and calendar
month in the training set:
\begin{equation}
  \hat{y}_{c,m,y}^{(\mathrm{naive})} =
    \tfrac{1}{|Y_{\mathrm{train}}|}
    \textstyle\sum_{y' \in Y_{\mathrm{train}}} y_{c,m,y'}
  \label{eq:naive}
\end{equation}
This baseline accounts for seasonality and represents the
simplest defensible forecast a county health officer could
make using historical records alone.

\noindent\textbf{Random Forest~\cite{breiman2001}.}
We train a Random Forest regressor on the pooled panel of all
counties, using $B=300$ trees, maximum depth 8, and minimum
leaf size 4, with county metadata included as features.

\noindent\textbf{XGBoost~\cite{chen2016} with Bayesian HPO.}
XGBoost minimizes a regularized objective over $K$ additive
tree functions:
\begin{equation}
  \mathcal{L} =
    \textstyle\sum_{i=1}^{n}
    \ell\!\left(y_i,\hat{y}_i^{(K)}\right)
    + \textstyle\sum_{k=1}^{K} \Omega(f_k)
  \label{eq:xgb_obj}
\end{equation}
where $\Omega(f_k) = \gamma T_k + \tfrac{1}{2}\lambda
\|\mathbf{w}_k\|^2$.
Hyperparameters are tuned using Optuna~\cite{akiba2019} with the
Tree-structured Parzen Estimator algorithm over 50 trials,
minimizing validation MAE over the search space:
$n_{\mathrm{est}} \in [100, 500]$,
$d_{\max} \in [3, 8]$,
$\eta \in [0.01, 0.30]$ (log-uniform),
subsample $\in [0.6, 1.0]$,
colsample\_bytree $\in [0.6, 1.0]$,
min\_child\_weight $\in [1, 10]$.

\subsection{Evaluation Metrics}

We report MAE as the primary regression metric:
\begin{equation}
  \mathrm{MAE} = \tfrac{1}{n}\textstyle\sum_{i=1}^{n}|y_i-\hat{y}_i|
\end{equation}
and RMSE as a secondary regression metric.
For outbreak detection we convert the regression output
to binary predictions using a threshold $\tau = Q_{0.75}
(y_{\mathrm{train}})$, defined on the training set only
and held fixed for all test-set evaluation, and report AUROC:
\begin{equation}
  \mathrm{AUROC} =
    \mathbb{P}\!\left(\hat{y}_i > \hat{y}_j
    \mid \tilde{y}_i = 1,\, \tilde{y}_j = 0\right)
\end{equation}
plus sensitivity, specificity, and $F_1$ at the same fixed
threshold $\tau$.
Global SHAP feature importance is measured as mean absolute
SHAP value:
$\bar{\phi}_j = \frac{1}{n}\sum_{i=1}^{n}|\phi_j^{(i)}|$,
where $\phi_j^{(i)}$ is the Shapley value for feature $j$ in
prediction $i$~\cite{lundberg2020}.

\subsection{External Spatial Validation}

Internal metrics are computed against a constructed target and
therefore cannot reveal whether the target's spatial structure
is right. We test this directly. For each target, we average
XGBoost test-period (2022--2023) predictions by county and
compute the Spearman rank correlation with held-out MIS PfPR in
2016, 2022, and their mean. Ranks are the quantity a programme
would act on (which county gets resources first), and are
comparable between incidence and prevalence even though the
scales are not. We report 95\% bootstrap confidence intervals
(2{,}000 county resamples). As a reference, we also correlate
the 2009--2011 survey anchor alone with the held-out rounds,
which measures how much spatial validity the model adds beyond
its input.

\subsection{Ablation Study Design}

To quantify the marginal contribution of each feature group,
we train six ablated versions of XGBoost, each omitting one
feature group while retaining all others.
Best hyperparameters from the full model are reused across
all ablated variants to isolate the effect of feature removal.
We report the change in test MAE relative to the full model.

\subsection{Lead-Time Analysis}

To characterize how accuracy degrades at longer horizons, we
rebuild the feature set for each horizon
$h \in \{1, 2, 3, 4, 6, 8\}$ months so that \emph{every}
time-varying predictor, including the autoregressive target
lags, uses only information available at $t-h$, retrain
XGBoost with the tuned hyperparameters, and evaluate on the same
2022--2023 test months. The seasonal na\"ive baseline is
recomputed for each horizon on the same rows.

\section{Results}

\subsection{Internal Performance}

Table~\ref{tab:results} reports test-set (2022--2023)
performance against each constructed target.

\begin{table}[t]
  \caption{Internal Test-Set Performance (Jan 2022--Dec 2023)}
  \label{tab:results}
  \centering
  \small
  \setlength{\tabcolsep}{3pt}
  \resizebox{\columnwidth}{!}{%
  \begin{tabular}{llcccccc}
    \toprule
    \textbf{Target} & \textbf{Model} & \textbf{MAE} & \textbf{RMSE}
      & \textbf{AUROC} & \textbf{Sens.} & \textbf{Spec.} & $F_1$\\
    \midrule
    \multirow{3}{*}{Census}
      & Seas.\ na\"ive & 117.5 & 148.2 & 1.000 & 1.00 & 0.81 & 0.45\\
      & Random Forest  &  64.0 &  81.3 & 0.988 & 1.00 & 0.94 & 0.73\\
      & XGBoost        & \textbf{57.2} & \textbf{72.6} & 0.994 & 1.00 & 0.94 & 0.72\\
    \midrule
    \multirow{3}{*}{MIS-anch.}
      & Seas.\ na\"ive & 138.1 & 164.9 & 1.000 & 1.00 & 0.78 & 0.09\\
      & Random Forest  &  79.7 & 101.6 & 0.932 & 0.00 & 0.97 & 0.00\\
      & XGBoost        & \textbf{60.9} & \textbf{76.2} & 0.982 & 0.75 & 0.97 & 0.32\\
    \bottomrule
    \multicolumn{8}{l}{\footnotesize MAE/RMSE in cases per 1{,}000;
      not comparable across targets.}\\
    \multicolumn{8}{l}{\footnotesize Outbreak: $y \geq Q_{0.75}(y_{\mathrm{train}})$;
      all metrics at that fixed threshold.}
  \end{tabular}}
\end{table}

On both targets XGBoost roughly halves the seasonal na\"ive
error (census: 117.5 $\rightarrow$ 57.2, $-51\%$; MIS-anchored:
138.1 $\rightarrow$ 60.9, $-56\%$) and outperforms Random Forest.
By regression metrics alone, the two pipelines look equally
good.

The classification metrics are less informative than they
appear. The seasonal na\"ive baseline, which simply repeats each
county's training-period monthly mean, reaches AUROC 1.000 on
both targets: because the target is built from a fixed seasonal
rainfall profile, \emph{which} county-months exceed the outbreak
threshold is fully determined by county and calendar month. An
AUROC near 1 on a constructed target therefore measures
seasonality, not predictive skill. In addition, national
incidence declines over the study period, so few test-period
county-months exceed the training-set threshold; on the
MIS-anchored target this leaves too few positives for stable
sensitivity and $F_1$ estimates (Random Forest predicts none).
We report these metrics for completeness and do not rely on
them.
These numbers measure how well the model recovers a target
that was itself built from national totals and rainfall
seasonality; Section~\ref{sec:spatial} tests whether that
target is right.

\begin{figure*}[t]
  \centering
  \includegraphics[width=\textwidth]{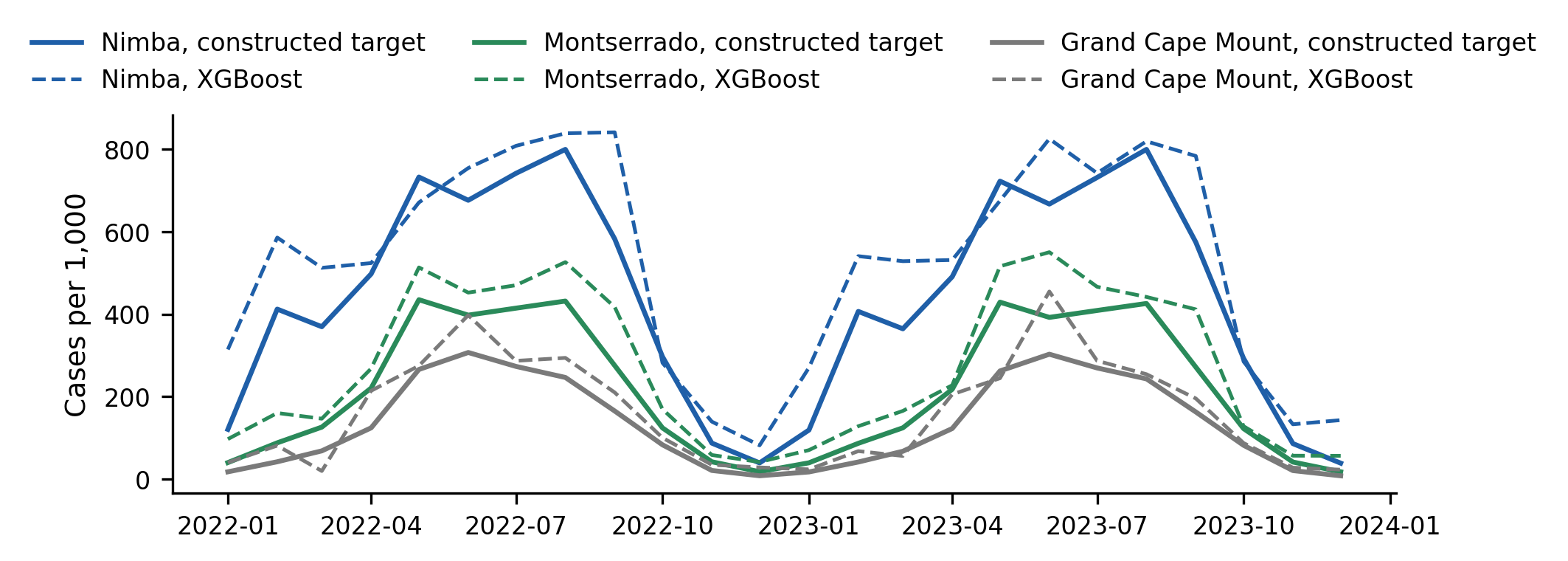}
  \caption{Predicted vs.\ constructed (census-weighted) incidence
    for three representative counties, test period 2022--2023.
    The close fit reflects recovery of the disaggregated target,
    not of observed cases.}
  \label{fig:timeseries}
\end{figure*}

\subsection{External Spatial Validation Against Held-Out MIS}
\label{sec:spatial}

\begin{figure*}[t]
  \centering
  \includegraphics[width=0.9\textwidth]{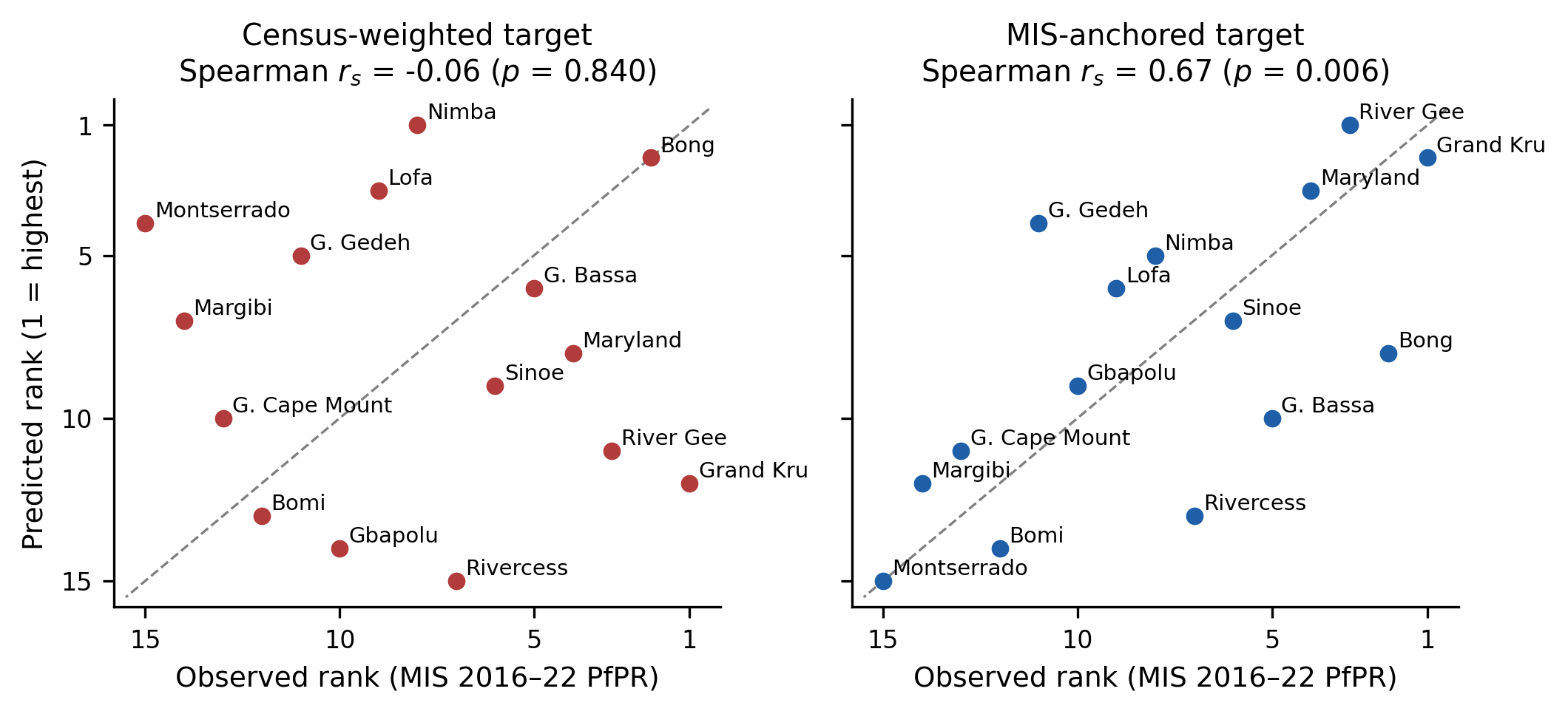}
  \caption{County rank of model predictions vs.\ rank of
    held-out MIS 2016--2022 mean PfPR. Census-weighted
    predictions (left) are unrelated to observed prevalence;
    MIS-anchored predictions (right) track it. Montserrado
    (lowest observed prevalence) is the clearest census
    failure.}
  \label{fig:mis_validation}
\end{figure*}

Table~\ref{tab:spatial} and Fig.~\ref{fig:mis_validation}
report the central result.

\begin{table}[t]
  \caption{Spearman Correlation of County Rankings with
    Held-Out MIS PfPR (n = 15 counties)}
  \label{tab:spatial}
  \centering
  \small
  \setlength{\tabcolsep}{4pt}
  \resizebox{\columnwidth}{!}{%
  \begin{tabular}{lccc}
    \toprule
    \textbf{Source of ranking} & \textbf{MIS 2016} & \textbf{MIS 2022}
      & \textbf{Mean}\\
    \midrule
    Census-weighted XGBoost & 0.19 & $-$0.37 & $-$0.06\\
      & {\scriptsize[$-$0.38, 0.65]} & {\scriptsize[$-$0.70, 0.12]} & {\scriptsize[$-$0.57, 0.45]}\\
    MIS-anchored XGBoost    & \textbf{0.73} & \textbf{0.49} & \textbf{0.67}\\
      & {\scriptsize[0.26, 0.94]} & {\scriptsize[$-$0.16, 0.89]} & {\scriptsize[0.19, 0.92]}\\
    2009--11 anchor only    & 0.75 & 0.45 & 0.65\\
      \quad(no model) & {\scriptsize[0.33, 0.95]} & {\scriptsize[$-$0.19, 0.83]} & {\scriptsize[0.16, 0.91]}\\
    \bottomrule
    \multicolumn{4}{l}{\footnotesize $p$-values: census 0.50 / 0.17 / 0.84;
      MIS-anch.\ 0.002 / 0.062 / 0.006;}\\
    \multicolumn{4}{l}{\footnotesize anchor 0.001 / 0.092 / 0.008.
      Brackets: 95\% bootstrap CI (2{,}000 resamples).}
  \end{tabular}}
\end{table}

\noindent\textbf{Census weighting is spatially invalid.}
Despite AUROC 0.994, the census-weighted model's county ranking
is uncorrelated with observed prevalence in 2016 ($r_s = 0.19$,
$p = 0.50$) and negatively, though not significantly, correlated
in 2022 ($r_s = -0.37$, $p = 0.17$).
The failures are systematic. Montserrado, which contains
Monrovia and has the lowest observed prevalence (rank 15 of
15, mean PfPR 11.9\%), is ranked fourth by the model because
census weighting scales burden with population. Grand Kru
and River Gee, the first and third highest-prevalence counties
(60.6\% and 49.0\%), are ranked 12th and 11th, because they are
small. The census pipeline ranks counties by size, not by
transmission.

\noindent\textbf{Survey anchoring restores spatial validity.}
Replacing census weights with 2009--2011 MIS prevalence yields
$r_s = 0.73$ ($p = 0.002$; 95\% CI 0.26--0.94) against
MIS~2016 and $r_s = 0.49$ ($p = 0.062$) against MIS~2022. Montserrado moves to rank 15
and the south-eastern counties (River Gee, Grand Kru,
Maryland) to ranks 1--3, matching observation. The weaker
agreement with 2022 is expected: the anchor is 11--13 years
older, and county prevalence has shifted since then (e.g., Bong
rose to the second-highest observed prevalence).

\noindent\textbf{The model adds little spatial information.}
The survey anchor alone, with no climate data and no model,
achieves $r_s = 0.75$ against 2016 and $0.65$ against the
2016--2022 mean, statistically indistinguishable from the full
pipeline ($0.73$ and $0.67$; the confidence intervals overlap
almost entirely). The between-county structure of the
predictions is inherited almost entirely from the target's
spatial weights; climate features do not correct it. This is
the expected behaviour of a model trained on a disaggregated
target, and it is the point: \emph{whatever spatial assumption
goes into the target comes out in the predictions, and
internal metrics cannot tell a correct assumption from a wrong
one.}

\subsection{Feature Importance and SHAP Analysis}

Table~\ref{tab:shap} reports the top 10 features for each
target.

\begin{table}[t]
  \caption{Top 10 Features by Mean $|\text{SHAP}|$ Value}
  \label{tab:shap}
  \centering
  \small
  \setlength{\tabcolsep}{4pt}
  \resizebox{\columnwidth}{!}{%
  \begin{tabular}{rlrlr}
    \toprule
    & \multicolumn{2}{c}{\textbf{Census}} & \multicolumn{2}{c}{\textbf{MIS-anchored}}\\
    \# & Feature & $\bar{\phi}_j$ & Feature & $\bar{\phi}_j$\\
    \midrule
    1  & \texttt{target\_lag1}  & 113.4 & \texttt{month\_cos}    & 97.7\\
    2  & \texttt{month\_cos}    &  64.9 & \texttt{target\_lag1}  & 78.5\\
    3  & \texttt{rural\_pct}    &  19.2 & \texttt{rain\_lag1}    & 16.0\\
    4  & \texttt{elevation\_m}  &  18.7 & \texttt{year\_norm}    & 12.5\\
    5  & \texttt{rain\_lag4}    &  17.9 & \texttt{rural\_pct}    &  9.5\\
    6  & \texttt{rain\_lag1}    &  12.0 & \texttt{rain\_cum4}    &  8.9\\
    7  & \texttt{rain\_cum4}    &   7.6 & \texttt{rain\_lag4}    &  7.8\\
    8  & \texttt{target\_lag2}  &   6.5 & \texttt{elevation\_m}  &  7.7\\
    9  & \texttt{rain\_lag3}    &   6.4 & \texttt{target\_lag2}  &  7.1\\
    10 & \texttt{humid\_lag1}   &   6.3 & \texttt{temp\_lag1}    &  6.4\\
    \bottomrule
  \end{tabular}}
\end{table}

On both targets the autoregressive lag and the seasonal cycle
dominate, which is what a model should learn from a target built
as national total $\times$ county weight $\times$ rainfall
seasonality. Rainfall lags carry real but secondary weight, and
their ranking differs between targets (lag~4 is fifth for census,
lag~1 third for MIS-anchored), so no single lag is robustly
preferred. Static county covariates rank higher under census
weighting, where they help the model reproduce population-driven
county differences. Because rainfall
also enters the target through the seasonal weights
(Eq.~\eqref{eq:temporal_weight}), we do not interpret these
importances as evidence of a biological lag; they describe the
fitted model, not transmission.

\subsection{Ablation Study}

Table~\ref{tab:ablation} reports the change in XGBoost test MAE
when each feature group is removed (best hyperparameters
reused).

\begin{table}[t]
  \caption{Feature Group Ablation --- XGBoost Test MAE}
  \label{tab:ablation}
  \centering
  \small
  \setlength{\tabcolsep}{4pt}
  \resizebox{\columnwidth}{!}{%
  \begin{tabular}{lcccc}
    \toprule
    & \multicolumn{2}{c}{\textbf{Census}} & \multicolumn{2}{c}{\textbf{MIS-anch.}}\\
    \textbf{Removed group} & MAE & $\Delta$\% & MAE & $\Delta$\%\\
    \midrule
    None (full, 29 feat.)   & 57.2 & ---         & 60.9  & ---\\
    Autoregressive (2)      & 93.0 & $+$62.4     & 108.2 & $+$77.8\\
    Climate lags (12)       & 57.1 & $-$0.2      & 68.3  & $+$12.3\\
    Anomaly (4)             & 57.9 & $+$1.2      & 73.9  & $+$21.4\\
    Temporal (4)            & 57.0 & $-$0.5      & 68.1  & $+$11.9\\
    Rolling stats (5)       & 53.7 & $-$6.3      & 63.2  & $+$3.8\\
    Structural (2)          & 38.2 & $-$33.4     & 56.0  & $-$8.0\\
    \bottomrule
  \end{tabular}}
\end{table}

Removing the autoregressive lags is the most damaging change on
both targets ($+62\%$ and $+78\%$): month-to-month persistence of
the target carries most of the predictive signal.
Beyond that, the two targets behave differently. On the census
target, removing climate lags, anomalies, or temporal features
changes MAE by about 1\% or less, so climate information adds
essentially nothing once the target's own lags are known. On
the MIS-anchored target, the same groups each add 12--21\%.
On both targets, \emph{removing} the two static county covariates
(rural fraction, elevation) \emph{improves} test MAE, by 33\%
on census and 8\% on MIS-anchored. These covariates appear to let
the model overfit county levels in 2016--2020 that shift in
2022--2023; we retain them in the main model for comparability
with the original feature set but recommend dropping them
in deployment. Because hyperparameters are tuned on the full
feature set and reused, these differences are indicative rather
than exact.

\subsection{Lead-Time Analysis}

\begin{table}[t]
  \caption{Lead-Time Degradation --- XGBoost vs.\ Na\"ive MAE}
  \label{tab:leadtime}
  \centering
  \small
  \setlength{\tabcolsep}{4pt}
  \resizebox{\columnwidth}{!}{%
  \begin{tabular}{ccccc}
    \toprule
    & \multicolumn{2}{c}{\textbf{Census}} & \multicolumn{2}{c}{\textbf{MIS-anch.}}\\
    $h$ (mo) & XGB & vs.\ na\"ive & XGB & vs.\ na\"ive\\
    \midrule
    1 & 57.2 & $-$51.3\% &  60.9 & $-$55.9\%\\
    2 & 82.0 & $-$29.8\% & 102.0 & $-$25.7\%\\
    3 & 87.3 & $-$25.0\% & 107.1 & $-$21.6\%\\
    4 & 92.7 & $-$20.0\% &  99.0 & $-$27.1\%\\
    6 & 89.6 & $-$21.9\% &  87.0 & $-$35.1\%\\
    8 & 95.9 & $-$16.0\% & 116.4 & $-$12.9\%\\
    \bottomrule
    \multicolumn{5}{l}{\footnotesize Na\"ive MAE recomputed per horizon
      (census 114--118; MIS 134--138).}
  \end{tabular}}
\end{table}

Table~\ref{tab:leadtime} shows that most of XGBoost's advantage
is lost after one month: MAE rises by 43\% (census) and 68\%
(MIS-anchored) from $h=1$ to $h=2$, the step at which the
most recent target value is no longer available. From $h=2$ to
$h=8$ the model stays 13--35\% below the na\"ive baseline, but
the curve is not monotone (on the MIS target, $h=6$ beats
$h=2$--$4$). We therefore do not claim an operational warning
window. The residual long-horizon gain is consistent with the
model tracking the declining national trend (via
\texttt{year\_norm} and lagged levels), which the na\"ive
training-period mean cannot do, rather than with forecasting
seasonal outbreaks. Because the target's seasonality is built
from mean CHIRPS profiles, none of these numbers measures
forecast skill against observed cases.

\section{Discussion}

\subsection{What This Paper Shows}

The central finding is a validation result, not a performance
number. Two pipelines that differ only in their spatial
disaggregation weights produce similar AUROC (0.994 and 0.982)
and similar MAE (57.2 and 60.9), yet one produces county rankings unrelated to household survey
prevalence and the other agrees with it
($r_s = 0.73$). Any study that reported only internal metrics
would have no way to tell them apart. In surveillance-poor
settings, where targets must be constructed, we argue that
\emph{external spatial validation against independent survey
data should be a reporting requirement}, not an optional
robustness check.

The second finding is about where the value lies. The
survey-anchored model's spatial validity ($r_s = 0.73$) is
inherited from its 2009--2011 anchor ($r_s = 0.75$). Climate
features drive the \emph{seasonal} shape of predictions, but
they do not discover between-county differences that the target
does not already contain. For a country like Liberia, the
highest-value input to a county risk model is a subnational
prevalence anchor; publicly available DHS/MIS surveys already
provide one for most of sub-Saharan Africa.

\subsection{What Cannot Be Validated}

Three things remain unvalidated. (1) \textbf{Temporal timing.}
MIS rounds are cross-sectional and fall in a single season, so
they validate between-county ranks, not month-to-month
dynamics; AUROC and MAE measure recovery of a constructed
seasonal target. (2) \textbf{Magnitude.} PfPR in children under
five and clinical incidence are different quantities; we
validate ranks only. (3) \textbf{Drift.} The weaker agreement
with 2022 ($r_s = 0.49$) shows that a 2009--2011 anchor ages;
updating the anchor with each new survey round is necessary,
and we have not tested how quickly validity decays.

\subsection{Why Not Deep Learning?}

With 840 training observations (60 months $\times$ 15
counties), sequence models face severe overfitting
risk~\cite{grinsztajn2022,fuller2025arima}. More importantly,
our results show that the binding constraint is the spatial
information in the target, which no architecture can create.

\subsection{Implications}

For programme use, the actionable output is the
survey-anchored county ranking, which places the south-east
(Grand Kru, River Gee, Maryland) at highest burden and
Montserrado at lowest, consistent with observed MIS prevalence.
A census-weighted pipeline would have directed resources toward
Montserrado and away from the south-east. The pipeline runs on
a laptop and can be refreshed monthly from CHIRPS and
Open-Meteo, but its rankings should be re-anchored with each
new MIS or DHS round.

\subsection{Limitations}

\noindent\textbf{Constructed target and circularity.}
Rainfall enters both the target (seasonal weights) and the
predictors, so internal metrics partly measure recovery of the
disaggregation. Our external validation addresses the spatial
dimension only.

\noindent\textbf{Survey limitations.}
RDT positivity in children 6--59 months is a prevalence
measure that reflects transmission imperfectly; county samples
are modest (90--673 children), so a county estimate near 50\%
from the smallest samples carries a sampling error of roughly
$\pm$10 percentage points before design effects, enough to swap
adjacent ranks; GPS displacement may misassign border clusters; and
with $n=15$ counties, confidence intervals on $r_s$ are wide.

\noindent\textbf{Rainfall-derived vegetation proxy.}
RVP is a transformation of CHIRPS rainfall, not observed NDVI,
and adds collinearity rather than independent information.

\noindent\textbf{No observed incidence.}
Monthly county HMIS data from the Liberia Ministry of Health
would allow temporal validation and remain the essential next
step before any operational use.

\noindent\textbf{Spatial autocorrelation.}
Counties are treated as independent; spatial random effects
may improve border-county estimates.

\section{Conclusion}

We asked what an open-data malaria pipeline can and cannot
validate in a country with no public subnational surveillance.
For Liberia, the answer is sharper than we expected. Internal
metrics (AUROC 0.98--0.99, matched by a seasonal na\"ive
baseline) are uninformative about spatial
validity: a census-weighted pipeline scores as well as a
survey-anchored one while ranking counties against observed
prevalence ($r_s = 0.19$ and $-0.37$, vs.\ $0.73$ and $0.49$).
Two historical household surveys supply nearly all the spatial
validity the pipeline has. The timing of county outbreaks
cannot be validated with public data.

For researchers building similar systems elsewhere, the
practical lessons are to anchor spatial disaggregation in
DHS/MIS prevalence rather than population, to validate against
held-out survey rounds, and to report that validation alongside
internal metrics. For the Liberia Ministry of Health and its
partners, the clearest path to temporal validation is public
release of monthly county HMIS data. The full pipeline and
validation code are open-source and transfer to any country
with a shapefile, a WHO incidence series, and a DHS/MIS survey.

\balance
\end{document}